\documentclass[letterpaper]{article}
\usepackage{microtype}
\usepackage{xcolor}
\usepackage{xurl}
\usepackage{float}
\usepackage{hyperref}
\usepackage[accepted]{mlsys2025}

\usepackage{amsmath}
\usepackage{graphicx}
\usepackage{tikz}

\usepackage{booktabs}
\usepackage{multirow}
\usepackage{array}
\usepackage{xspace}
\usepackage{listings}
\usepackage{enumitem}
\usepackage{balance}

\newcommand{\sysname}{Reflex\xspace}
\newcommand{\edf}{EDF\xspace}
\newcommand{\tetriserve}{TetriServe+\xspace}
\newcommand{\PHB}[1]{\noindent\textbf{#1}\hspace{.5em}}

\mlsystitlerunning{Reflex: Serving Interactive World Models in Real Time}

\begin{document}

\twocolumn[
\mlsystitle{Reflex: Serving Interactive World Models in Real Time}

\mlsyssetsymbol{equal}{*}

\begin{mlsysauthorlist}
\mlsysauthor{Xiaoxiao Jiang}{equal}
\mlsysauthor{Hanfeng Lu}{equal}
\mlsysauthor{Wei Wang}{}
\par\vspace{4pt}
Hong Kong University of Science and Technology
\end{mlsysauthorlist}

\vskip 0.3in
\begin{abstract}
Interactive world models generate continuous video conditioned on live user
controls, requiring fast session startup, stall-free playback, and low
action-to-display latency. Serving these workloads faces two coupled
challenges: dynamic session arrivals require activating additional workers
without delaying initial playback, while generating video ahead to build a
playback buffer and share GPUs leaves unplayed frames vulnerable to
invalidation when user controls change. To meet these requirements, we present \sysname, a serving system that
couples elastic runtime execution with real-time session and chunk scheduling.
At the runtime level, \sysname provisions new workers via parallel peer-GPU
RDMA weight transfers and a local all-gather, supports stage-boundary pause and
in-place KV rollback when controls change, and enables low-overhead GPU
borrowing through a three-step sequence-parallel transition that immediately
expands KV-independent computation, prepares the expanded KV layout in the
background, and writes back only incremental KV updates upon scale-down. At the
scheduling level, \sysname routes arriving sessions between active and newly
starting workers to minimize first-chunk completion time, and schedules
stage-level GPU borrowing across a rolling lookahead window to sustain
continuous playback and accelerate urgent action responses.
Evaluated on a 32-GPU H800 cluster with LingBot-World 2.0 (14B), \sysname
reduces time to first chunk by up to 44.0\%, playback stall ratio by up to
66.3\%, and time to action by up to 65.3\%, while improving the continuity
index by up to 30.5\% over state-of-the-art baselines.
\end{abstract}

]

\printAffiliationsAndNotice{\mlsysEqualContribution}

\section{Introduction}
\label{sec:introduction}

Interactive world models allow users to steer a generated world through
movement, camera control, and other live inputs~\cite{matrixgame2_2025,
lingbotworld2026,lingbotworld2_2026}. Unlike offline generation of a finite
clip from a fixed prompt, these models maintain long-lived interactive
sessions: an autoregressive diffusion transformer (AR-DiT) generates
successive video chunks through multiple denoising steps (forwards)
conditioned on live controls and cached history, while earlier chunks play at
the client~\cite{selfforcing2025,lingbotworld2_2026}.

Serving interactive sessions requires meeting three user-facing objectives
simultaneously: \emph{fast startup} when a session arrives, \emph{continuous
playback} without stalls, and \emph{timely action feedback} when controls
change. Meeting all three is difficult because buffering video to sustain
playback and share GPUs conflicts with rapid action response. When user
controls persist across consecutive chunks, generating ahead builds a client
\emph{playback buffer} that absorbs compute fluctuations and creates slack to
multiplex GPUs across sessions. However, when a user changes controls,
unplayed chunks generated under old controls become stale: playing them out
forces the new action to wait behind buffered frames, whereas discarding them
consumes playback slack and requires urgent regeneration before the currently
playing chunk ends.

At the same time, new session arrivals and action-triggered regeneration
compete with ongoing streams for cluster GPUs. Because strict per-chunk
playback deadlines limit batching, rising session demand requires activating
additional workers---yet cold model loading and runtime initialization on
idle GPUs delay arriving sessions before their first chunk can run. Existing
serving systems address only parts of this problem. Request-level DiT
schedulers~\cite{tetriserve2025,gfdit2026} adjust parallelism for isolated
requests without persistent session state or playback buffers, while streaming
video systems~\cite{turboserve2026} manage persistent sessions and capacity
scaling without handling mid-stream buffer invalidation or urgent regeneration.
Moreover, because each session maintains a persistent attention KV cache across
chunks, naively changing a session's sequence-parallel GPU group to accelerate
an urgent chunk incurs costly cross-GPU KV redistribution.

In this paper, we present \sysname, a serving system for interactive world
models. Rather than optimizing server-side generation latency in isolation,
\sysname directly targets what the user experiences on screen: fast session
startup, uninterrupted playback, and low action-to-display latency
(\S\ref{sec:scheduling-problem}, \S\ref{sec:evaluation}). Following our
workload characterization (\S\ref{sec:motivation}), \sysname addresses three
core technical challenges:

\textbf{First}, \sysname eliminates cold-start bottlenecks when scaling workers
under bursty session arrivals (\S\ref{sec:worker-scaling-routing}). Loading
multi-gigabyte model weights from storage takes tens of seconds, and host-memory
caches frequently miss during demand spikes~\cite{faascale2026}. \sysname
instead provisions new workers directly from active workers' GPU memory: source
GPUs transmit disjoint weight shards in parallel over RDMA, and destination
GPUs reconstruct the full model via an intra-worker all-gather. Because active
workers may be occupied by ongoing streams while a newly activated worker is
still receiving weights, \sysname further employs a startup-aware router that
compares queueing delay on active workers against remaining RDMA transfer time
on starting workers to minimize first-chunk completion time.

\textbf{Second}, \sysname enables fine-grained GPU multiplexing across stateful
sessions through decoupled sequence parallelism and stage scheduling
(\S\ref{sec:elastic-sp-and-stage-scheduling}). While sessions with
buffered frames can pause at stage boundaries to lend GPUs to deadline-critical
peers, naively rescaling whole-model sequence parallelism stalls execution on
full KV cache redistribution during both scale-up and scale-down. To overcome
this overhead, \sysname decouples each stage's attention degree ($A$) from its
KV-independent compute degree ($S$) via a three-step transition protocol: it
immediately expands KV-independent layers and VAE decoding onto borrowed GPUs
while keeping attention on the original GPUs, prepares the expanded KV layout
in the background before switching to full attention parallelism for longer
borrows, and writes back only incremental KV updates upon scale-down. A
real-time stage scheduler then plans upcoming stages across a rolling lookahead
window to maximize on-time chunk delivery and minimize cumulative playback
stall.

\textbf{Third}, \sysname reconciles lookahead buffering with rapid action
feedback through in-place KV rollback and action response scheduling
(\S\ref{sec:rollback-and-action-scheduling}). Applying new user controls only
to unstarted chunks forces stale buffered frames to play out, whereas saving
full KV snapshots after every chunk wastes GPU memory. When controls change
mid-stream, \sysname aborts superseded in-flight generation at the next stage
boundary, restores the sliding-window KV context in place by delaying
reclamation of evicted KV entries, and locally repairs the worker's stage plan
to borrow GPUs from buffered peers so the response chunk finishes before the
currently playing chunk ends.

Putting it together, we evaluate \sysname{} on a 32-GPU H800 cluster with
LingBot-World 2.0 (14B) across realistic streaming arrival and interaction
traces (\S\ref{sec:evaluation}). Compared with state-of-the-art and
deadline-driven baselines, \sysname{} reduces time to first chunk by up to
44.0\%, playback stall ratio by up to 66.3\%, and time to action by up to
65.3\%, while improving the continuity index by up to 30.5\%.

\section{Background}
\label{sec:background}

\subsection{Real-Time Interactive Video Generation}

\begin{figure}[t]
  \centering
  \includegraphics[width=\columnwidth]{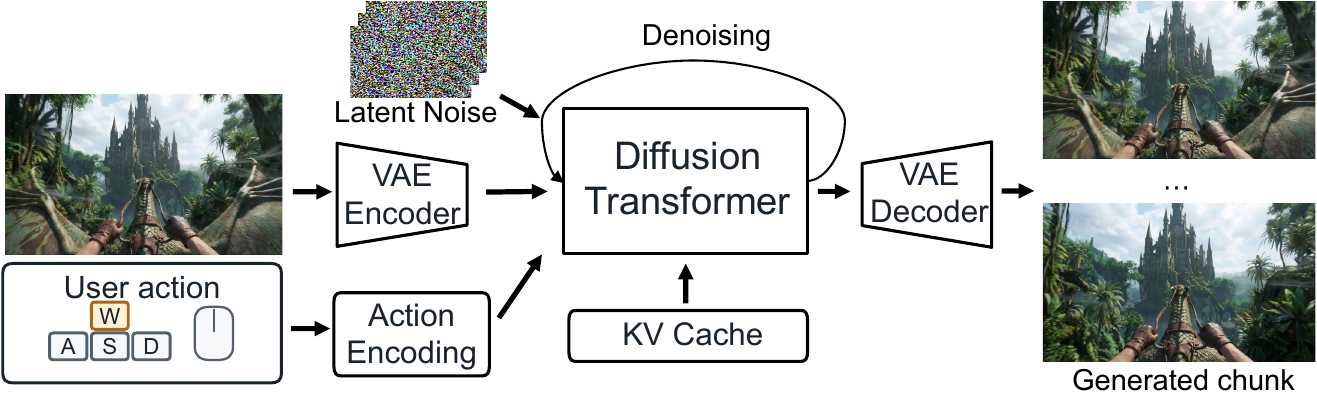}
  \vspace{-15pt}
  \caption{Chunk generation conditioned on an input image and user actions.}
  \label{fig:diffusion-workflow}
  \vspace{-15pt}
\end{figure}

\PHB{Chunk-wise AR-DiT execution.}
Interactive world models generate continuous video conditioned on live keyboard
and mouse \emph{actions} and preceding video~\cite{genie3_2025,worldplay2025,
lingbotworld2_2026,matrixgame2_2025}. Autoregressive diffusion transformers
(AR-DiTs) generate one \emph{chunk} of consecutive frames at a
time~\cite{lingbotworld2026}, which serves as the model's atomic unit of video
generation. Figure~\ref{fig:diffusion-workflow} shows this execution path: a
variational autoencoder (VAE) encodes the initial input image, the
DiT~\cite{dit2023} denoises each chunk over multiple denoising steps (forwards)
conditioned on user actions and cached history, and the VAE decodes the
resulting latents into frames~\cite{latentdiffusion2022}.

\PHB{Persistent KV cache and sequence parallelism.}
Across successive chunks, the DiT maintains a persistent attention KV
cache over a sliding window of recent
chunks~\cite{lingbotworld2026,causvid2025,selfforcing2025,longlive2026,
motionstream2026,rollingforcing2025}. Because each chunk attends to KV states
produced by preceding chunks, this stateful history couples consecutive chunks'
execution and GPU placement. To meet real-time latency targets, sequence
parallelism (SP) partitions DiT tokens across multiple GPUs while VAE decoding
is partitioned spatially~\cite{xdit2024}. Under SP, each GPU holds a disjoint
shard of the session's persistent attention KV cache; consequently, changing a
session's attention SP degree across chunks or steps requires redistributing
historical KV state across GPUs.

\subsection{Video Streaming and Interactive Responsiveness}
\label{sec:video-streaming-background}

In video streaming systems, video is delivered in discrete chunks into a client
\emph{playback buffer} that absorbs network and compute
fluctuations~\cite{huang2014buffer,yin2015control,mao2017neural}, and user
Quality of Experience (QoE) is evaluated through initial startup delay (time to
first chunk, TTFC), continuity index (CI, the on-time chunk delivery rate),
and playback stall (rebuffering)
ratio~\cite{coolstreaming2005,dobrian2011understanding,yin2015control,slackserve2026,turboserve2026}.
Interactive streaming systems such as cloud gaming additionally require low
\emph{time to action} (TTA)---the end-to-end latency from a user control input
to the first displayed frame reflecting that input---and high action deadline
attainment~\cite{claypool2006latency,shea2013cloud,outatime2015,looptailor2025}.

\begin{figure}[t]
  \centering
  \includegraphics[width=\columnwidth,trim=56bp 124bp 43bp 89bp,clip]
    {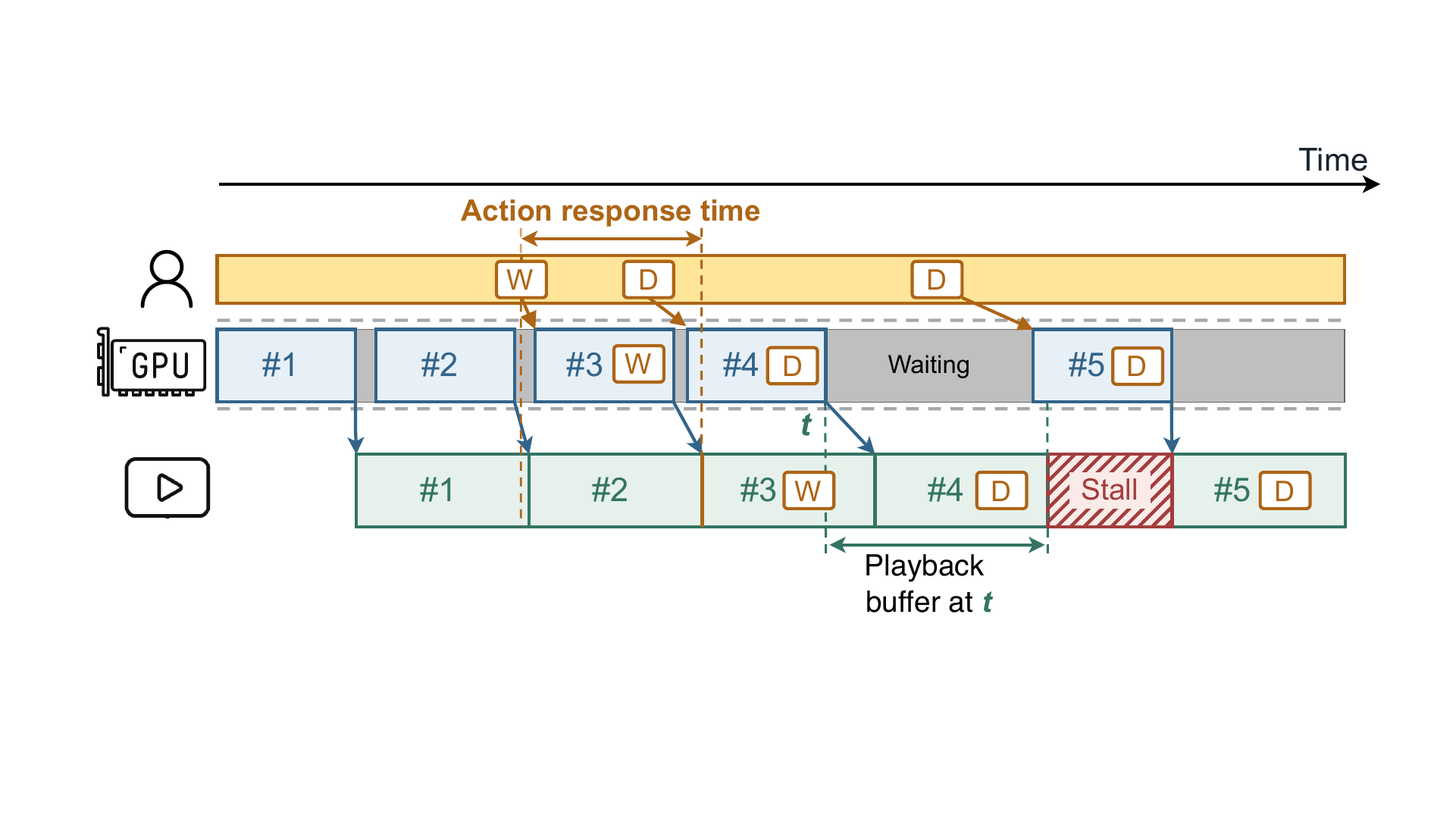}
  \vspace{-15pt}
  \caption{Interaction, generation, and playback timelines, showing action
  response time, the playback buffer at time $t$, and a stall before
  chunk \#5.}
  \vspace{-15pt}
  \label{fig:interaction-timeline}
\end{figure}

In generative world-model serving, chunk-level buffering and interactive
responsiveness directly interact (Figure~\ref{fig:interaction-timeline}).
Because generated chunks wait in the playback buffer for earlier chunks to
finish playing, server-side chunk completion and displayed user feedback are
distinct events: action W conditions chunk~\#3, which finishes generating while
chunk~\#2 is still playing, so the user's action response time ends only when
chunk~\#3 begins playing. At time $t$, the playback buffer holds the unplayed
remainder of chunk~\#3 and all of chunk~\#4; conversely, if the next chunk is
not ready when the buffer drains, playback stalls (as before chunk~\#5). When
user controls change mid-stream, unplayed buffered chunks generated under old
controls become stale, requiring the serving system to coordinate playback
buffering with per-action response targets (\S\ref{sec:scheduling-problem}).

\section{Motivation}
\label{sec:motivation}
\label{sec:observations}
\label{sec:characterization}
\label{sec:opportunities-challenges}

To understand the systems requirements of interactive world-model serving, we
characterize streaming session arrivals, per-chunk execution latency, and user
interaction traces for LingBot-World 2.0 (14B)~\cite{lingbotworld2_2026} on
NVIDIA H800 GPUs, and identify three resulting systems challenges.

\begin{figure}[t]
  \centering
  \includegraphics[width=\columnwidth]{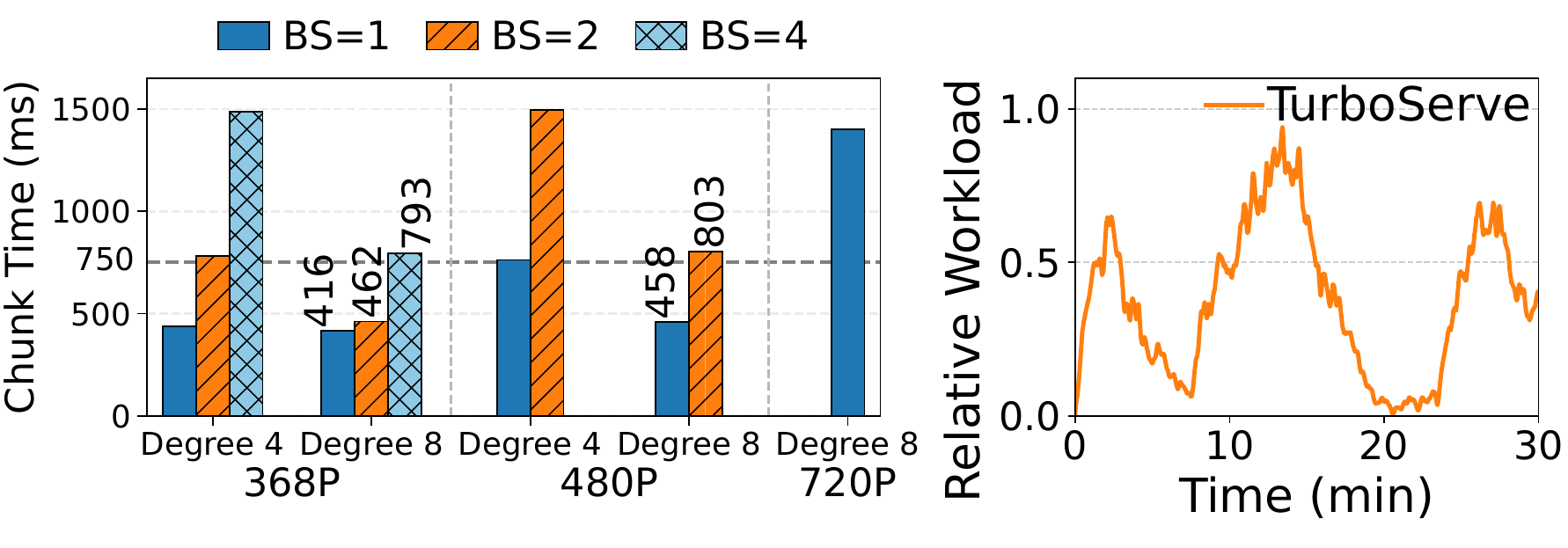}
  \vspace{-15pt}
  \caption{
  \textbf{Left:} Per-chunk execution time for LingBot-World 2.0 (14B) on H800
  GPUs across resolutions, batch sizes (BS), and parallelism degrees; the
  dashed line marks the 750~ms chunk playback duration (12 frames at 16~fps).
  \textbf{Right:} Normalized concurrent session demand over a 30-minute
  streaming trace~\cite{turboserve2026}.}
  \label{fig:chunk-time-by-batch}
  \label{fig:demand-variation}
  \vspace{-15pt}
\end{figure}

\PHB{Observation 1: Fluctuating session demand and tight deadlines require dynamic worker scaling.}
Figure~\ref{fig:demand-variation} (right) shows the number of concurrent active
sessions over a 30-minute production streaming trace~\cite{turboserve2026}.
Active concurrency varies sharply over time, ranging from near zero to a peak
of 107 concurrent sessions; statically provisioning GPU workers for peak
concurrency leaves 62.16\% of cluster capacity idle on average across the
trace. At the same time, Figure~\ref{fig:chunk-time-by-batch} (left) compares
per-chunk generation latency---summing five DiT denoising steps and VAE
decoding---against the 750~ms steady-state chunk playback duration (12 frames
at 16~fps), showing that this sub-second deadline leaves little headroom to
absorb load spikes through batching: even with 8-way parallelism, increasing
the batch size from 1 to 2 at 480p raises chunk latency from 458~ms to 803~ms,
violating the 750~ms budget; 368p supports at most batch size 2 (462~ms, versus
793~ms at batch size 4), and 720p exceeds 750~ms even at batch size 1. Serving
fluctuating concurrent sessions therefore requires dynamically activating
additional GPU workers~\cite{turboserve2026}. However, loading multi-gigabyte
model weights from storage takes tens of seconds~\cite{serverlessllm2024}, and
local host-memory caching or pipelined
initialization~\cite{serverlessllm2024,torpor2025,prism2026,hydraserve2026}
frequently suffers cache misses during demand bursts~\cite{faascale2026}.
Avoiding startup delays thus poses our first challenge (\textbf{C1}): rapidly
provisioning new workers from peers already in GPU memory and deciding whether
an arriving session will finish its first chunk sooner by waiting on an existing
worker or by starting a new one.

\PHB{Observation 2: Coarse chunk-level parallelism mismatches per-session playback slack.}
Figure~\ref{fig:chunk-time-by-batch} (left) also shows that coarse whole-chunk
parallelism rarely matches a session's instantaneous deadline margin, and
parallel speedup varies across resolutions and stages. At 368p (batch size~1),
4-way parallelism already finishes well below 750~ms to build playback slack,
while expanding to 8 GPUs (416~ms) yields minimal speedup due to communication
overhead over fewer tokens. At 480p (batch size~1), 8-way parallelism completes
a chunk in 458~ms and accumulates 292~ms of playback slack (leaving nearly 40\%
of the 750~ms cycle unused once the buffer is full), whereas 4-way parallelism
requires 762~ms and slowly drains buffered slack. Holding a fixed GPU
allocation across an entire chunk thus over-provisions buffered sessions while
starving sessions with tight deadlines (e.g., during startup or buffer
recovery). Although a buffered session could pause between stages to lend GPUs
for the few stages that benefit from acceleration, existing request-level DiT
schedulers~\cite{tetriserve2025,tridentserve2025,gfdit2026} ignore cross-chunk
buffer slack, and naively rescaling whole-model sequence
parallelism~\cite{xdit2024} across steps stalls execution on full
redistribution of the persistent attention KV
cache~\cite{lingbotworld2026,selfforcing2025} during both scale-up and
scale-down. Exploiting brief playback slack therefore poses a second challenge
(\textbf{C2}): stage-level multi-chunk scheduling paired with an elastic
parallelism mechanism that avoids blocking on full KV cache migration.

\begin{table}[t]
  \centering
  \caption{Action persistence and lookahead prediction accuracy across $k$
  consecutive future chunks.}
  \label{tab:action-persistence}
  \small
  \setlength{\tabcolsep}{4pt}
  \begin{tabular}{@{}lrrrr@{}}
    \toprule
    Dataset & Mean run & \multicolumn{3}{c}{Consecutive correctness (\%)} \\
    \cmidrule(l){3-5}
     & (chunks) & $k=1$ & $k=2$ & $k=3$ \\
    \midrule
    VPT      & 3.37 & 70.48 & 53.82 & 43.47 \\
    WorldCam & 2.38 & 58.07 & 34.77 & 21.37 \\
    \bottomrule
  \end{tabular}
  \vspace{-15pt}
\end{table}

\PHB{Observation 3: User actions persist across consecutive chunks, enabling lookahead buffering but causing mid-stream invalidation.}
We analyze chunk-level user action sequences, consisting of WASD movement and
camera turning directions, from VPT Contractor
Demonstrations~\cite{vptContractor2022} and WorldCam gameplay
recordings~\cite{worldcamData2026}. Table~\ref{tab:action-persistence} reports
the mean run length of identical consecutive actions and the accuracy of a
simple lookahead policy that repeats the current action across the next $k$
chunks. User controls remain unchanged for an average of 3.37 consecutive
chunks in VPT and 2.38 chunks in WorldCam; repeating the current action
correctly predicts the next chunk in 70.48\% and 58.07\% of chunks,
respectively. However, prediction accuracy degrades to 43.47\% and 21.37\% at a
three-chunk horizon, indicating that deep lookahead buffers are frequently
invalidated when users change controls. Existing streaming video systems either
apply new inputs only to unstarted future
chunks~\cite{turboserve2026,sglangDiffusion2026} or model non-interactive
prompt switches as simple slack resets~\cite{slackserve2026}, forcing users to
wait for stale buffered frames to play out; conversely, discarding buffered
chunks leaves little time before the currently playing chunk ends. Reconciling
lookahead buffering with rapid action feedback thus poses a third challenge
(\textbf{C3}): rolling back invalidated state in place and borrowing GPUs from
buffered peer sessions to accelerate regeneration.

\section{Design}
\label{sec:design}

\begin{figure}[t]
  \centering
  \includegraphics[width=\columnwidth]
    {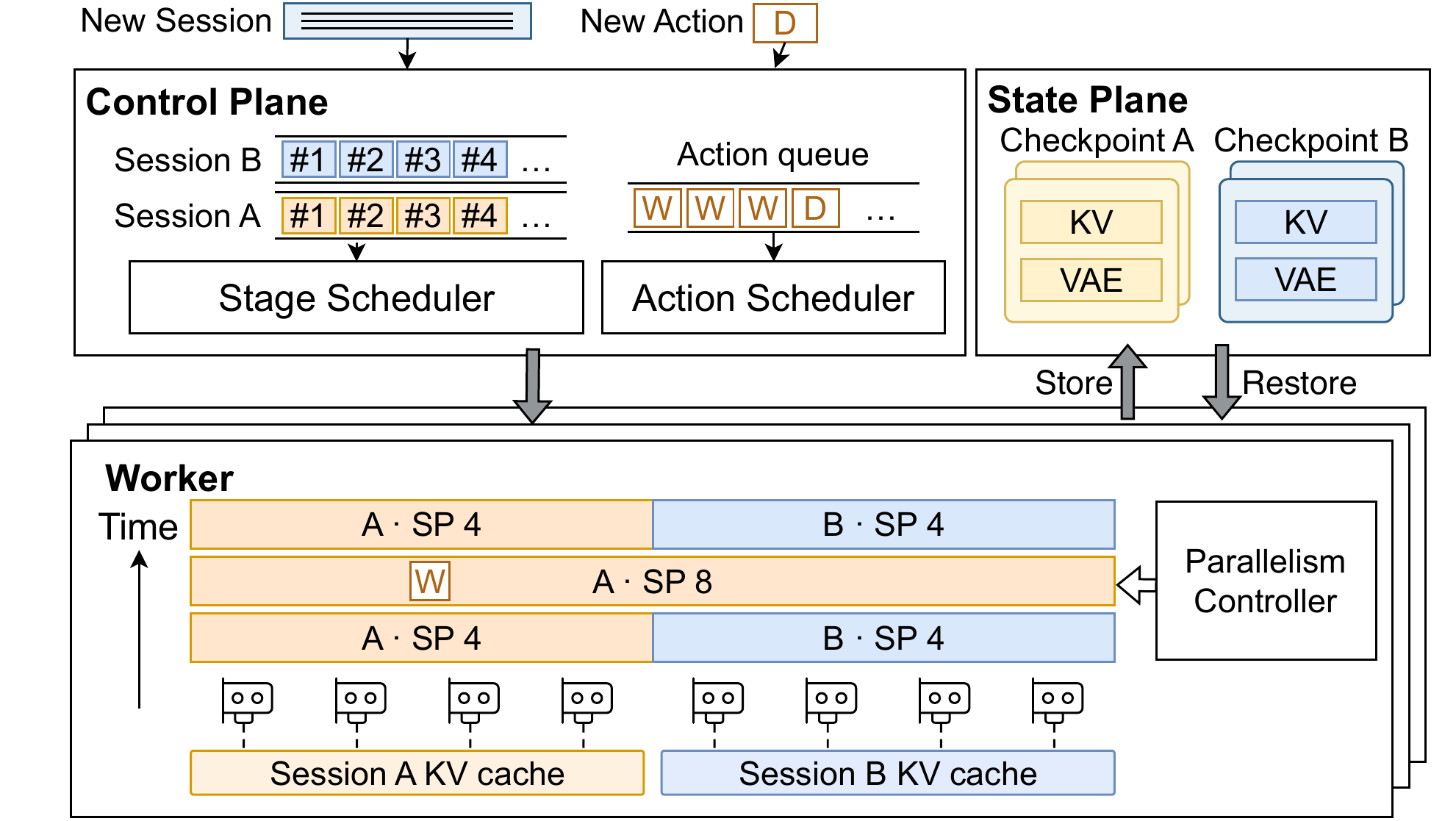}
  \vspace{-15pt}
  \caption{Overview of \sysname{}'s architecture.}
  \label{fig:Overview}
  \vspace{-15pt}
\end{figure}

In this section, we present \sysname, a serving system for interactive world
models that jointly optimizes session startup latency (TTFC), playback
continuity, and time to action (TTA). Following the three challenges in
\S\ref{sec:opportunities-challenges}, \sysname comprises three core designs:
fast worker scaling and startup-aware routing (\S\ref{sec:worker-scaling-routing}),
decoupled $(A,S)$ sequence parallelism with stage scheduling
(\S\ref{sec:elastic-sp-and-stage-scheduling}), and in-place state rollback with
action response scheduling (\S\ref{sec:rollback-and-action-scheduling}).

\subsection{System Overview}
\label{sec:overview}

Figure~\ref{fig:Overview} illustrates the architecture of \sysname, which
consists of a centralized \emph{Control Plane}, a \emph{State Plane}, and a
cluster of multi-GPU \emph{Workers}. The Control Plane tracks per-session chunk
queues (e.g., sessions~$A$ and~$B$ generating chunks~\#1--\#4) and incoming user
action queues through two schedulers: a \emph{Stage Scheduler} that plans
multi-session execution stages and an \emph{Action Scheduler} that handles
mid-stream control updates. The State Plane manages per-session checkpoints
(Checkpoints~$A$ and~$B$), storing and restoring each session's attention KV and
VAE states across chunk boundaries. Within each Worker, \sysname decomposes each
video chunk into fine-grained execution stages (individual Transformer denoising
steps and VAE decoding). Each session keeps its persistent KV cache pinned to a
fixed set of \emph{KV-owner GPUs} at base sequence-parallel (SP) degree~$A$
(e.g., four GPUs each for sessions~$A$ and~$B$ at SP~4), while a
\emph{Parallelism Controller} dynamically scales individual stages across peer
sessions' \emph{helper GPUs} at degree~$S \ge A$ (e.g., SP~8).

\PHB{End-to-End Workflow.}
As shown in Figure~\ref{fig:Overview}, when a new session arrives, \sysname
routes it across active workers---or provisions a new worker from active peers
over RDMA when scaling out---to minimize first-chunk completion time
(\S\ref{sec:worker-scaling-routing}). During streaming, the Stage Scheduler
maintains a rolling multi-session stage plan
(\S\ref{sec:slack-aware-staged-scheduler}) while the worker stores
chunk-boundary KV and VAE checkpoints in the State Plane; by default,
sessions~$A$ and~$B$ execute concurrently on their respective KV-owner GPUs
($A\cdot\text{SP~4}$ and $B\cdot\text{SP~4}$). When a new action (e.g.,
\texttt{D}) arrives mid-stream in the action queue, the Action Scheduler aborts
invalidated in-flight generation at the next stage boundary, restores the
session's valid KV and VAE checkpoint in place from the State Plane
(\S\ref{sec:stage-and-rollback-mechanisms}), and updates the worker's execution
plan (\S\ref{sec:action-changes}). Guided by the updated plan, the Parallelism
Controller pauses the buffered peer session~$B$ at a stage boundary and expands
the urgent session across all eight GPUs (e.g., $A\cdot\text{SP~8}$ under action
\texttt{W}) via decoupled $(A,S)$ parallelism
(\S\ref{sec:parallelism-controller}), before returning the borrowed GPUs so both
sessions resume at SP~4.

\subsection{Fast Worker Scaling and Startup-Aware Routing}
\label{sec:worker-scaling-routing}
\label{sec:runtime-mechanisms}

\subsubsection{Fast Worker Provisioning via RDMA}
\label{sec:fast-worker-startup}

To address \textbf{C1} (\S\ref{sec:opportunities-challenges}), \sysname
activates additional GPU workers as concurrent session demand rises,
but loading multi-gigabyte model weights from storage can stall arriving
sessions. Host-memory caches cannot reliably hide this latency: production
trace replays show that 36\% and 64\% of worker startups miss in host memory
and fall back to SSD reads~\cite{faascale2026}. In our testbed, loading
LingBot-World 2.0 weights from SSD takes 18\,s.

To eliminate storage bottlenecks, \sysname transfers model weights directly
from active workers' GPU memory over RDMA. When activating a new worker, each
source GPU in an active peer worker sends a disjoint shard of the model weights
in parallel over RDMA. The destination GPUs then reconstruct the full weights
through an intra-worker all-gather and write them into their local model
buffers. Together, the parallel RDMA transfer and local all-gather complete in
474\,ms on a four-GPU worker and 281\,ms on an eight-GPU worker, reducing cold
worker startup from tens of seconds to sub-second latency
(\S\ref{sec:worker-startup-microbenchmark}).

\subsubsection{Startup-Aware Session Routing}
\label{sec:session-routing}

Even with sub-second RDMA provisioning, a newly activated worker may still be
receiving model weights when a session arrives, while existing active workers
may be busy serving ongoing streams. Naively routing every new session to an
already-active worker incurs queueing behind in-flight chunks during demand
bursts, whereas unconditionally waiting for the new worker delays sessions when
an active worker is about to free GPUs.

\sysname resolves this trade-off by estimating when each candidate worker with
free KV-owner capacity would complete the arriving session's first chunk. Using
the worker's current execution plan and offline-profiled stage latencies, let
$T_{\mathrm{queue}}^{\mathrm{existing}}$ denote the waiting time for available
GPUs on an existing worker, $T_{\mathrm{transfer}}^{\mathrm{new}}$ the
remaining RDMA weight-transfer and all-gather time on a starting worker, and
$T_{\mathrm{first}}^{\mathrm{existing}}, T_{\mathrm{first}}^{\mathrm{new}}$ the
profiled first-chunk generation times. The estimated first-chunk completion time is
\begin{equation}
  T = \min\left\{
    T_{\mathrm{queue}}^{\mathrm{existing}} + T_{\mathrm{first}}^{\mathrm{existing}},\;
    T_{\mathrm{transfer}}^{\mathrm{new}} + T_{\mathrm{first}}^{\mathrm{new}}
  \right\}.
\label{eq:startup-routing}
\end{equation}
\sysname routes the arriving session to the worker that minimizes $T$ and binds
its persistent KV state to that worker's KV-owner GPUs (\S\ref{sec:evaluation-end-to-end}).

\subsection{Elastic Sequence Parallelism and Stage Scheduling}
\label{sec:elastic-sp-and-stage-scheduling}

\subsubsection{Decoupled $(A,S)$ Parallelism}
\label{sec:parallelism-controller}
\label{sec:elastic-sequence-parallelism}

\begin{figure}[tb]
  \centering
  \includegraphics[width=0.5\columnwidth]{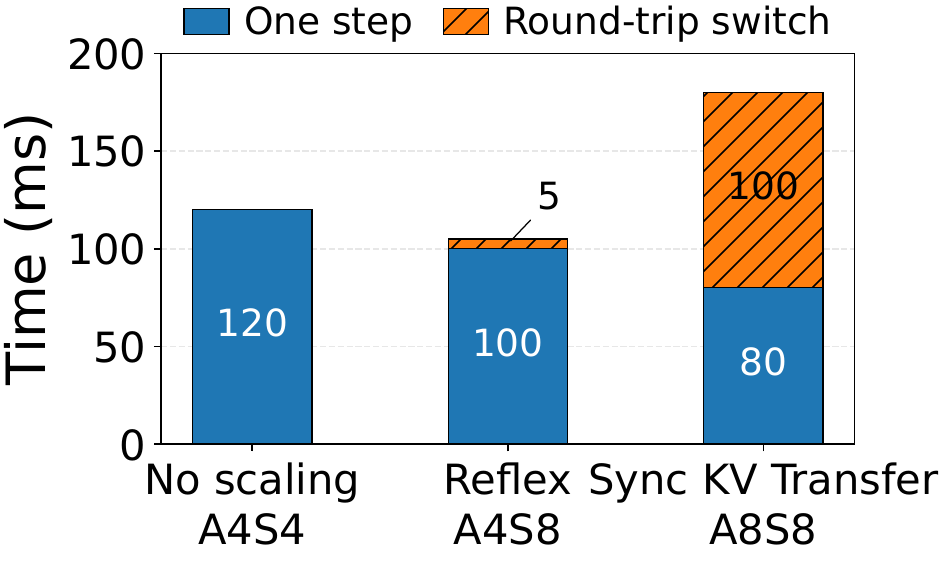}
  \vspace{-15pt}
  \caption{Execution and switching costs at 480p on H800 GPUs.
  $A$ and $S$ denote the parallelism degrees for attention and
  KV-independent computation, respectively.}
  \label{fig:parallelism-breakdown}
  \vspace{-15pt}
\end{figure}

To address \textbf{C2} (\S\ref{sec:opportunities-challenges}), a session with
buffered frames can pause at any stage boundary---between denoising forwards or
before VAE decoding---to lend its GPUs as helper GPUs to a deadline-critical
peer (Observation~2). However, lent GPUs are often available for only a few
steps, and unlike stateless DiT serving~\cite{tetriserve2025}, synchronously
rescaling whole-model sequence parallelism must redistribute the session's
historical KV cache across GPUs. For LingBot-World 2.0 at 480p on H800 GPUs
(Figure~\ref{fig:parallelism-breakdown}), scaling from four to eight GPUs cuts
per-step execution time from 120\,ms to 80\,ms, but synchronous KV
redistribution (Sync KV Transfer) during scale-up and scale-down adds
100\,ms of overhead, requiring at least three of a
chunk's five denoising steps to pay off
(\S\ref{sec:parallelism-controller-microbenchmark}).

Because only self-attention accesses the historical KV cache while
KV-independent layers (linear projections and FFNs) depend only on current-step
activations and weights, \sysname decouples the attention degree ($A$) from the
KV-independent compute degree ($S$), denoted $\text{A}A\text{S}S$. When a
four-GPU session (A4S4) borrows four helper GPUs, \sysname executes a
three-step transition:
(1)~\emph{Immediate compute expansion ($\text{A4S4}\rightarrow\text{A4S8}$):}
at the first forward boundary, the four helper GPUs immediately join
KV-independent computation ($S=8$) while historical KV stays on the four
KV-owner GPUs ($A=4$), cutting single-step round-trip scaling time from 180\,ms
(A8S8) to 105\,ms, a 41.7\% reduction
(Figure~\ref{fig:parallelism-breakdown};
\S\ref{sec:parallelism-controller-microbenchmark});
(2)~\emph{Background KV preparation ($\text{A4S8}\rightarrow\text{A8S8}$):}
while running in A4S8, \sysname copies historical KV shards to the helper GPUs
and records ongoing KV updates in the background, switching to A8S8 at the next
stage boundary once the replica catches up (or returning to A4S4 if released
earlier); and
(3)~\emph{Incremental KV write-back ($\text{A8S8}\rightarrow\text{A4S4}$):}
upon scale-down, \sysname restores the A4 state using the retained A4 KV copy
plus only the incremental KV updates from A8S8 before releasing the helper GPUs.

\subsubsection{Stage Scheduling}
\label{sec:scheduling-problem}
\label{sec:action-aware-scheduler}
\label{sec:resource-flow-planning}
\label{sec:slack-aware-staged-scheduler}

\PHB{Problem Formulation and Objective.}
Within each worker, the scheduler maintains an execution plan $Q$ over a
lookahead window $[t_0,t_H]$ specifying each stage's $(A,S)$ or VAE
parallelism, GPU assignment, and execution order (\textbf{C2} and \textbf{C3}).
Each session $s_i$, arriving at $a_i$, generates chunks $c_{i,k}$ of playback
duration $T_{\mathrm{chunk}}$ with deadline $D_{i,k}$ ($a_i$ plus the TTFC
budget for $c_{i,1}$, and the scheduled playback deadline thereafter). When a
user action arrives while chunk $p_i$ is playing, $q_i$ denotes the first chunk
reflecting that action. From per-session playback state and offline-profiled
stage execution and switching costs, the scheduler estimates each chunk's
client-ready time $C_{i,k}(Q)$ subject to buffer and KV checkpoint capacity
limits.

Over $[t_0,t_H]$, $N_{\mathrm{on}}(Q)$ counts chunks and action-response chunks
($q_i=p_i+1$) that meet $D_{i,k}$, $\mathrm{Stall}(Q)$ sums incremental
rebuffering delays after startup across sessions (where any stall shifts
subsequent chunk playback by the stall duration), and $\mathrm{TTFC}(Q)$ sums
first-chunk latencies ($C_{i,1}-a_i$) of newly arrived sessions. The scheduler
prioritizes $N_{\mathrm{on}}$, then $-\mathrm{Stall}$, and then
$-\mathrm{TTFC}$:
\begin{equation}
  \mathrm{Score}(Q)=
  \bigl(
    N_{\mathrm{on}}(Q),\;
    -\mathrm{Stall}(Q),\;
    -\mathrm{TTFC}(Q)
  \bigr).
\label{eq:scheduling-objective}
\end{equation}

\begin{algorithm}[t]
\caption{Stage scheduling}
\label{alg:stage-scheduling}
\label{alg:stage-borrowing}
\small
\setboolean{ALC@noend}{true}
\renewcommand{\algorithmicrequire}{\textbf{Input:}}
\renewcommand{\algorithmicensure}{\textbf{Output:}}
\begin{algorithmic}[1]
\REQUIRE Current plan $Q$ with running and committed stages fixed; unscheduled chunks in $[t_0,t_H]$
\ENSURE Updated plan $Q$
\WHILE{unscheduled chunks remain}
  \STATE $\mathcal{C}\gets\emptyset$
  \FOR{each session $s_i$ with unscheduled chunks}
    \STATE Add $s_i$'s first unscheduled chunk to $\mathcal{C}$
  \ENDFOR
  \STATE $c_A\gets\arg\min_{c_{i,k}\in\mathcal{C}}\bigl(D_{i,k}-C_{i,k}(Q)\bigr)$
  \IF{$c_A$ misses $D_A$ under $Q$}
    \STATE $Q_0\gets Q$; $\mathcal{L}\gets\{Q_0\}$
    \FOR{each supported $\chi$ and legal $[S_B,F_B]$, ordered by $(s=\max\{S_B,r_A\},\,s+T_A)$}
      \STATE $Q'\gets$ schedule $c_A(\chi)$ at $s$ in $Q_0$ and update completion times
      \SHORTIF{$Q'$ violates execution or capacity constraints}{\textbf{continue}}
      \IF{$s+T_A\le D_A$ \textbf{and} $s+\tau\le F_B$}
        \STATE $Q\gets Q'$; \textbf{break}
      \ENDIF
      \STATE $\mathcal{L}\gets\mathcal{L}\cup\{Q'\}$
    \ENDFOR
    \IF{no candidate passed the on-time check}
      \STATE $Q\gets\arg\max_{Q'\in\mathcal{L}}\mathrm{Score}(Q')$
    \ENDIF
  \ENDIF
  \STATE Mark $c_A$ as scheduled
\ENDWHILE
\STATE \textbf{return} $Q$
\end{algorithmic}
\end{algorithm}

\PHB{Borrowing Windows and Two-Tier Search.}
By default, each session executes on its KV-owner GPUs. When a chunk $c_A$
cannot meet its deadline $D_A$ under its baseline allocation,
Algorithm~\ref{alg:stage-scheduling} searches for a donor session~$B$ with
buffered unplayed video. Because $B$ needs time $R_B$ to restore state and
finish its own next chunk before its buffer drains at $D_B$, each stage
boundary of $B$'s GPU group $G$ defines a legal borrowing window $[S_B, F_B]$,
where $S_B$ is the earliest stage boundary at which $G$ finishes $B$'s
preceding stage and $F_B=D_B-R_B$ is the latest on-time return time. For a
candidate configuration $\chi$ with input-ready time $r_A$, start time
$s=\max\{S_B,r_A\}$, remaining completion time $T_A$, and borrow duration
$\tau$, Algorithm~\ref{alg:stage-borrowing} first checks for
\emph{buffer-covered borrowing} ($s+T_A\le D_A$ and $s+\tau\le F_B$, Lines
11--12), where $B$'s buffer completely absorbs $\tau$ and both sessions finish
on time. If no candidate meets both deadlines, the scheduler falls back to a
\emph{stall-minimizing trade-off} (Lines 14--15), selecting the valid plan in
$\mathcal{L}$ maximizing $\mathrm{Score}(Q')$ so that borrowing is accepted if
and only if it increases $N_{\mathrm{on}}$ or reduces total stall across
sessions.

\subsection{In-Place State Rollback and Action Response Scheduling}
\label{sec:rollback-and-action-scheduling}

\begin{figure}[t]
  \centering
  \includegraphics[width=\columnwidth]{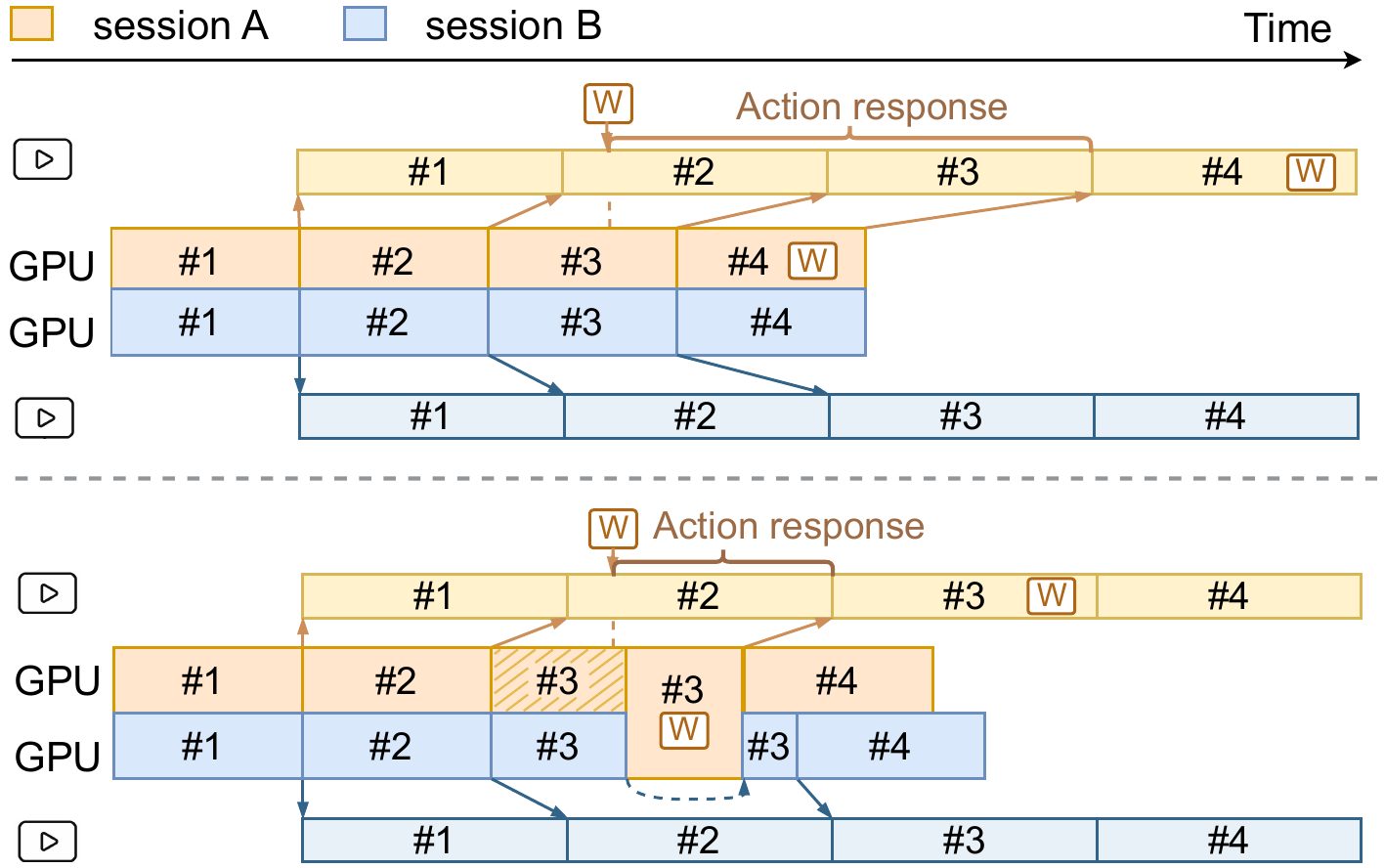}
  \vspace{-15pt}
  \caption{Action response scheduling across two sessions without preemption
  (\textbf{top}) and with \sysname{}'s preemption, rollback, and GPU borrowing
  (\textbf{bottom}).}
  \label{fig:action-aware-scheduler}
  \vspace{-15pt}
\end{figure}

\subsubsection{Mid-Stream Preemption and In-Place KV Rollback}
\label{sec:stage-and-rollback-mechanisms}

\PHB{Stage-Boundary Preemption.}
To address \textbf{C3} (\S\ref{sec:opportunities-challenges}), each chunk's
latent time steps provide discrete action slots filled in FIFO order from the
session's action queue without overwriting earlier inputs. When a user action
arrives at time $t$ while chunk $p_i$ is playing, \sysname first attempts to
place it into $p_i+1$ (\S\ref{sec:action-changes}). Once the response chunk
$q_i$ is selected, the runtime binds the action if generation has not started,
or reuses buffered frames if their predicted control matches the new action;
otherwise, it aborts invalidated in-flight generation at the next stage
boundary and discards superseded unplayed chunks from $q_i$ onward.

\PHB{In-Place KV Checkpoint Restoration.}
Regenerating chunk $p_i+1$ requires restoring the session's sliding-window KV
state to the boundary before $p_i+1$. Saving a separate full-window KV snapshot
after every chunk would duplicate multi-gigabyte KV state across the lookahead
horizon. Instead, \sysname delays freeing KV entries evicted as lookahead
generation advances and shares overlapping history in place: for example, if
lookahead has reached chunk~\#4 under a two-chunk window (active chunks~\#2
and~\#3), \sysname restores chunk~\#3's context simply by reattaching the
retained chunk-\#1 KV entries alongside the active chunk-\#2 entries, freeing
retained entries only after all dependent chunks are played or superseded.

\subsubsection{Action Response Scheduling}
\label{sec:action-changes}

Figure~\ref{fig:action-aware-scheduler} illustrates how \sysname handles an
action~\texttt{W} arriving for session~$A$ at time $t$ while chunk~\#2
($p_i=2$) is playing and chunk~\#3 is already generating on $A$'s GPUs.
Applying \texttt{W} only to the next unstarted chunk~\cite{sglangDiffusion2026}
plays out the stale chunk~\#3 first and delays visual feedback until chunk~\#4
(Figure~\ref{fig:action-aware-scheduler}, top). Instead, \sysname targets
$q_i=p_i+1$ (chunk~\#3, due at $D_A=D_{i,p_i+1}$): it aborts in-flight
chunk~\#3 at the next stage boundary (hatched box) and restores $A$'s KV state
(\S\ref{sec:stage-and-rollback-mechanisms}). Because only a shortened budget
$D_{i,p_i+1}-t$ remains before chunk~\#2 finishes playing, $A$'s own GPUs
alone cannot finish chunk~\#3 on time. Meanwhile, session~$B$ is generating
its chunk~\#3 ahead of playback while its client plays chunk~\#2; $B$
therefore pauses at stage boundary $S_B$ to lend its GPUs so $A$ can expand
across both GPU groups (tall \texttt{\#3\,W} block), finish before $D_A$, and
return the GPUs before $F_B$ for $B$ to still meet $D_B$
(Figure~\ref{fig:action-aware-scheduler}, bottom).

To schedule this response with minimal overhead, \sysname reuses the candidate
construction in Algorithm~\ref{alg:stage-borrowing}: it enumerates supported
configurations and legal GPU release positions, inserts the response
computation into the current plan $Q_0$, and updates affected completion times
while keeping peer sessions' configurations, GPU assignments, and relative GPU
execution orders fixed. Among valid candidate plans that deliver $p_i+1$ by its
original deadline $D_{i,p_i+1}$ (including plans using only the session's own
GPUs), \sysname selects the plan maximizing $\mathrm{Score}$
(Equation~\ref{eq:scheduling-objective}), which accounts for any deadline miss
induced on a donor session. If no valid plan delivers $p_i+1$ on time, \sysname
keeps or finishes the existing $p_i+1$ output and applies the action at
$p_i+2$ through regular generation without repeating the insertion search.

\subsection{Implementation}
\label{sec:implementation}

\sysname is built in Python and C++ atop SGLang
Diffusion~\cite{sglangDiffusion2026}, with C++ scheduling logic exposed to
Python, PyTorch NCCL over RDMA for cross-node weight transfers, and
pre-created communication groups for elastic sequence parallelism.

\section{Evaluation}
\label{sec:evaluation}
We evaluate \sysname{}'s end-to-end performance in terms of startup latency,
playback continuity, and action responsiveness under varying session arrival
rates and interaction frequencies (\S\ref{sec:evaluation-end-to-end}), and then
isolate the effectiveness of its individual runtime and scheduling designs
(\S\ref{sec:evaluation-ablation}).

\subsection{Experimental Setup}

\PHB{Testbed and model.}
We conduct our evaluation on a four-node cluster equipped with 32 NVIDIA H800
GPUs (eight GPUs per node) interconnected via 400~Gbps InfiniBand. We serve the
14B variant of LingBot-World 2.0~\cite{lingbotworld2_2026} at $640\times368$
(368p) and $848\times480$ (480p) resolutions; each session retains its requested
resolution throughout its lifetime. In steady-state decoding, each chunk runs
five denoising steps over three latent time steps (providing three FIFO action
slots per chunk) and VAE decoding to generate 12 video frames
($T_{\mathrm{chunk}}=12/16=0.75$~seconds at 16~fps).

\PHB{Workloads.} We synthesize multi-session streaming workloads using session
arrival patterns and durations derived from TurboServe's released production
trace~\cite{turboserve2026}. For each session, we sample a continuous user
action sequence from VPT Contractor Demonstrations~\cite{vptContractor2022},
preserving the original input order, repeated states, and empty controls. We
independently vary session arrival rates and action submission intervals while
preserving the sampled action sequences. The serving system observes each user
action only upon its arrival.

\PHB{Baselines.} Because existing serving systems do not jointly manage
persistent world-model sessions and mid-stream buffer invalidation, we implement
two strong deadline-aware baselines on top of our runtime for a fair comparison:
\begin{itemize}[leftmargin=*,nosep]
  \item \textbf{EDF:} We extend SGLang Diffusion~\cite{sglangDiffusion2026} with
  chunk-level earliest-deadline-first (EDF) scheduling, fixed per-session
  sequence parallelism, and on-demand model weight loading when activating new
  workers.

  \item \textbf{TetriServe+:} We integrate TetriServe's elastic
  sequence-parallel scheduler~\cite{tetriserve2025} into our system, treating
  each chunk as a scheduling job with a playback deadline while retaining
  parallelism changes at denoising-step boundaries. We also equip it with
  \sysname{}'s fast RDMA worker startup to isolate the
  benefits of stage-level GPU multiplexing and action-response scheduling.
\end{itemize}
\begin{figure*}[t]
  \centering
  \includegraphics[width=\textwidth]{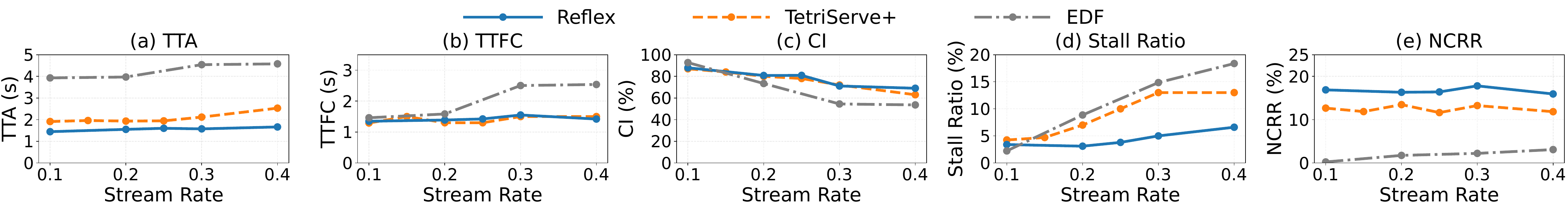}
  \vspace{-12pt}
  \caption{End-to-end performance of \sysname{} and the baselines
  under varying stream rate scales.
  From left to right: TTA, TTFC, CI, stall ratio, and NCRR.}
  \label{fig:stream-end2end}
  \vspace{-10pt}
\end{figure*}
\PHB{Metrics.}
Following \S\ref{sec:video-streaming-background} and
\S\ref{sec:scheduling-problem}, we evaluate five client-side metrics:
\begin{itemize}[leftmargin=*,nosep]
  \item \textbf{Time to first chunk (TTFC, $\downarrow$):} $C_{i,1}-a_i$, the
  startup latency from session arrival ($a_i$) until the first chunk is
  playable at the client ($C_{i,1}$).
  \item \textbf{Continuity index (CI, $\uparrow$):} The fraction of chunks ready
  at the client by their original playback
  deadlines~\cite{coolstreaming2005,slackserve2026},
  $\mathrm{CI}=\frac{1}{|\mathcal S|}\sum_{s\in\mathcal S}(N_s^{\mathrm{on}}/N_s)$,
  where $\mathcal S$ is the set of admitted sessions, $N_s$ is the total
  required chunks for session~$s$ (including missing chunks), and
  $N_s^{\mathrm{on}}$ counts those playable by their scheduled deadlines.
  \item \textbf{Stall ratio ($\downarrow$):} The fraction of session time spent
  rebuffering after playback
  begins~\cite{dobrian2011understanding,yin2015control},
  $T_{\text{stall}}/(T_{\text{play}}+T_{\text{stall}})$.
  \item \textbf{Time to action (TTA, $\downarrow$):} $P_{i,q_i}-t_e$, the latency
  from an action submitted at client time $t_e$ (while chunk~$p_i$ plays) until
  the chunk $c_{i,q_i}$ containing its assigned FIFO slot begins playing on
  screen ($P_{i,q_i}$). Because actions fill slots in FIFO order without
  overwriting (and reuse buffered lookahead when controls match) under all
  methods, every action is displayed and included in TTA.
  \item \textbf{Next-chunk response rate (NCRR, $\uparrow$):} The fraction of
  all submitted actions that take effect in the immediately following playback
  chunk ($q_i=p_i+1$).
\end{itemize}

\subsection{End-to-End Performance}
\label{sec:evaluation-end-to-end}

\PHB{Performance vs. Stream Rate.}
We first evaluate \sysname{} and the baselines under varying session arrival
rates (stream rate scales from 0.1 to 0.4) while keeping the GPU budget and
traffic burstiness (the coefficient of variation of session inter-arrival times)
fixed. Across the sweep, we scale only the inter-arrival intervals between
sessions, preserving session durations, resolutions, and per-session action
sequences. As shown in Figure~\ref{fig:stream-end2end}, \sysname{} consistently
outperforms both \tetriserve{} and \edf{} across all five metrics as session
contention increases.

For interactive responsiveness (Figure~\ref{fig:stream-end2end}, first and fifth
panels), \edf{} and \tetriserve{} incur high TTA and low NCRR across all arrival
rates because they do not preempt in-flight stages upon mid-stream control
changes, forcing users to wait behind stale buffered frames or chunk-level
rescheduling boundaries. In contrast, \sysname{} aborts invalidated generation
at the next stage boundary, restores KV state in place, and borrows helper GPUs
to accelerate urgent regeneration (\S\ref{sec:rollback-and-action-scheduling}).
As a result, \sysname{} sustains the highest NCRR across all stream rates and
reduces TTA by up to 34.3\% and 65.3\% compared with \tetriserve{} and \edf{},
respectively.

For playback continuity (Figure~\ref{fig:stream-end2end}, third and fourth
panels), all three systems experience few playback stalls at the lowest stream
rate (0.1). As the arrival rate increases, \edf{} degrades rapidly because its
fixed sequence parallelism cannot accelerate deadline-critical chunks under
contention. \tetriserve{} improves on-time delivery through elastic sequence
parallelism, but its binary per-chunk deadline-attainment objective does not
capture the duration of playback stalls. \sysname{} combines decoupled $(A,S)$
parallelism with stage scheduling (\S\ref{sec:elastic-sp-and-stage-scheduling})
to determine GPU lending windows from playback buffer slack and evaluate their
effects across upcoming chunks, preferring lower cumulative stall among plans
with the same on-time count. Across the sweep, \sysname{} improves CI by up to
30.5\% and reduces the stall ratio by up to 66.3\%. At the highest tested rate
(0.4), \sysname{} maintains a 69.0\% CI (versus 63.0\% for \tetriserve{} and
53.6\% for \edf{}) while limiting the stall ratio to 6.6\%, compared with
13.0\% for \tetriserve{} and 18.4\% for \edf{}.

Finally, for session startup (Figure~\ref{fig:stream-end2end}, second panel),
\edf{}'s TTFC rises sharply under heavier load due to queueing and on-demand
weight loading when scaling out workers. Leveraging peer-GPU RDMA weight
provisioning and startup-aware routing (\S\ref{sec:worker-scaling-routing}),
\sysname{} maintains low and stable TTFC across all arrival rates, matching
\tetriserve{} (which shares \sysname{}'s fast startup mechanism) and reducing
TTFC by up to 44.0\% compared with \edf{} at the highest tested rate.

\begin{figure}[t]
  \centering
  \includegraphics[width=\columnwidth]{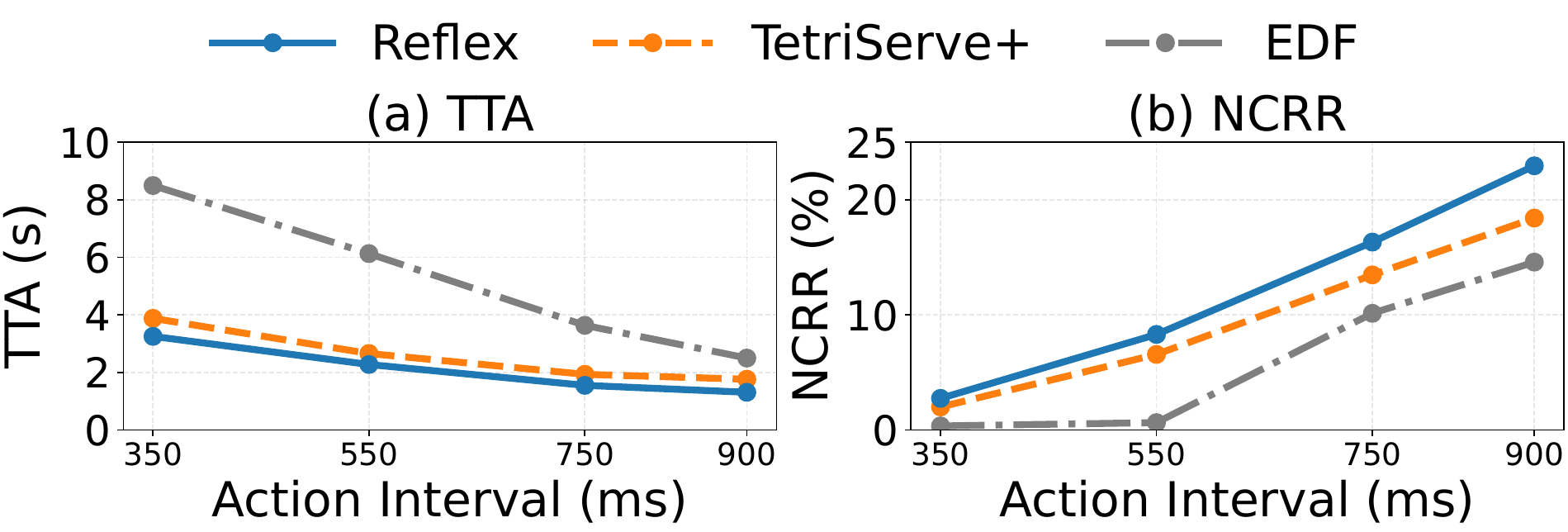}
  \vspace{-12pt}
  \caption{End-to-end action responsiveness under varying action intervals.
  \textbf{Left:} TTA.
  \textbf{Right:} Next-chunk response rate (NCRR).}
  \label{fig:action-end2end}
  \vspace{-10pt}
\end{figure}

\begin{table}[t]
  \centering
  \caption{TTFC, CI, and stall ratio under varying action intervals.
  Values are means $\pm$ standard deviations across the four intervals.}
  \label{tab:action-interval-summary}
  \small
  \setlength{\tabcolsep}{4pt}
  \begin{tabular}{@{}lccc@{}}
    \toprule
    Method & TTFC (s) & CI (\%) & Stall ratio (\%) \\
      
    \midrule
    \sysname    & $1.36 \pm 0.06$ & $80.2 \pm 1.5$ & $4.0 \pm 0.8$ \\
    \tetriserve & $1.30 \pm 0.03$ & $80.2 \pm 1.4$ & $6.6 \pm 0.7$ \\
    \edf        & $1.63 \pm 0.07$ & $74.9 \pm 1.2$ & $7.9 \pm 0.6$ \\
    \bottomrule
  \end{tabular}
  \vspace{-12pt}
\end{table}

\PHB{Performance vs. Action Interval.}
We next evaluate how interaction frequency affects serving performance by
varying the interval between consecutive user actions from 350\,ms to 900\,ms
while fixing the stream rate scale at 0.2 and keeping all other settings
unchanged. As shown in Figure~\ref{fig:action-end2end}, TTA decreases and NCRR
increases for all three systems as the action interval lengthens. When actions
arrive every 350--550\,ms---faster than the 750\,ms chunk playback
duration---frequent control updates repeatedly invalidate unplayed lookahead
chunks and create intense regeneration contention. As the action interval
approaches and exceeds the chunk duration (750--900\,ms), sessions build
playback buffer slack between consecutive actions, allowing more control changes
to be absorbed cleanly and reflected in the immediately following playback
chunk. Across the entire sweep, \sysname{} consistently achieves the lowest TTA
and highest NCRR by preempting invalidated chunks at stage boundaries and
borrowing peer GPUs for urgent regeneration, reducing TTA by up to 25.7\% and
62.9\% and increasing NCRR by up to 4.5 and 8.4 percentage points over
\tetriserve{} and \edf{}, respectively (reaching 22.9\% NCRR at 900\,ms versus
18.4\% and 14.6\%).

Crucially, \sysname{}'s rapid action responses do not degrade video playback
continuity. Because the scheduler restricts GPU borrowing to donor sessions'
buffer-covered windows or stall-minimizing trade-offs
(\S\ref{sec:slack-aware-staged-scheduler}), TTFC, CI, and stall ratio remain
stable across all action intervals (Table~\ref{tab:action-interval-summary}):
\sysname{} matches \tetriserve{} in TTFC and CI while maintaining a stall ratio
of 3.1--4.8\% ($4.0 \pm 0.8\%$ on average), outperforming both \tetriserve{}
($6.6 \pm 0.7\%$) and \edf{} ($7.9 \pm 0.6\%$).

\subsection{Mechanism Ablations}
\label{sec:evaluation-ablation}

\begin{figure}[t]
  \centering
  \includegraphics[width=0.68\columnwidth]{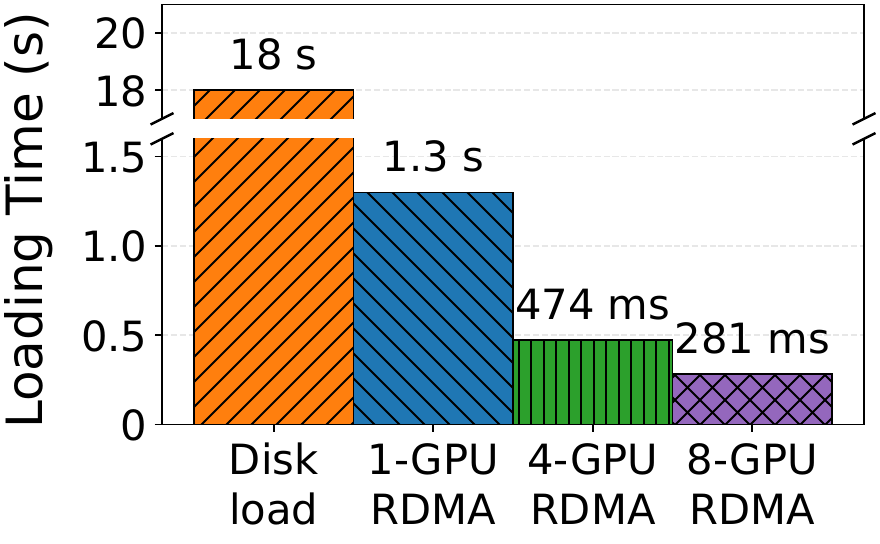}
  \vspace{-12pt}
  \caption{Model weight loading latency when activating a new worker across
  different loading methods.}
  \label{fig:worker-loading-time}
  \vspace{-12pt}
\end{figure}

\PHB{Effectiveness of Fast Worker Provisioning.}
\label{sec:worker-startup-microbenchmark}
To isolate the benefit of \sysname{}'s parallel peer-GPU RDMA weight
provisioning (\S\ref{sec:fast-worker-startup}), we measure the model loading
latency when activating a new LingBot-World 2.0 (14B) worker under four
methods: local SSD (\emph{Disk load}), single-GPU RDMA transfer (\emph{1-GPU
RDMA}), and \sysname{}'s parallel shard transfer with local all-gather across
four GPUs (\emph{4-GPU RDMA}) and eight GPUs (\emph{8-GPU RDMA}). As shown in
Figure~\ref{fig:worker-loading-time}, loading from local SSD takes 18\,s due to
storage I/O bottlenecks, and single-GPU RDMA still requires 1.3\,s due to
single-link bandwidth limits. By transmitting disjoint shards in parallel over
RDMA and reconstructing the full model via a local all-gather, \sysname{}
reduces loading latency to 474\,ms on four GPUs and 281\,ms on eight
GPUs---achieving $38.0\times$ and $64.1\times$ speedups over disk loading
($2.7\times$ and $4.6\times$ over single-GPU RDMA) and completing within a
single chunk playback window ($T_{\mathrm{chunk}}=750$\,ms).

\begin{figure}[t]
  \centering
  \includegraphics[width=0.39\columnwidth]{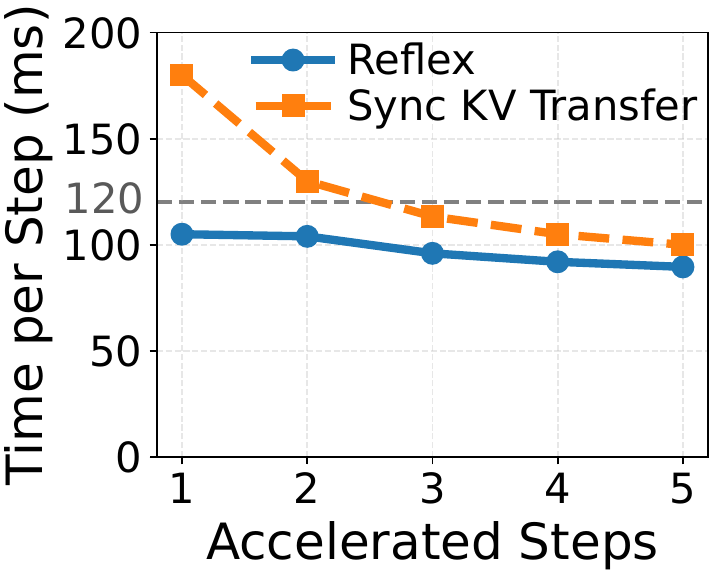}
  \includegraphics[width=0.55\columnwidth]{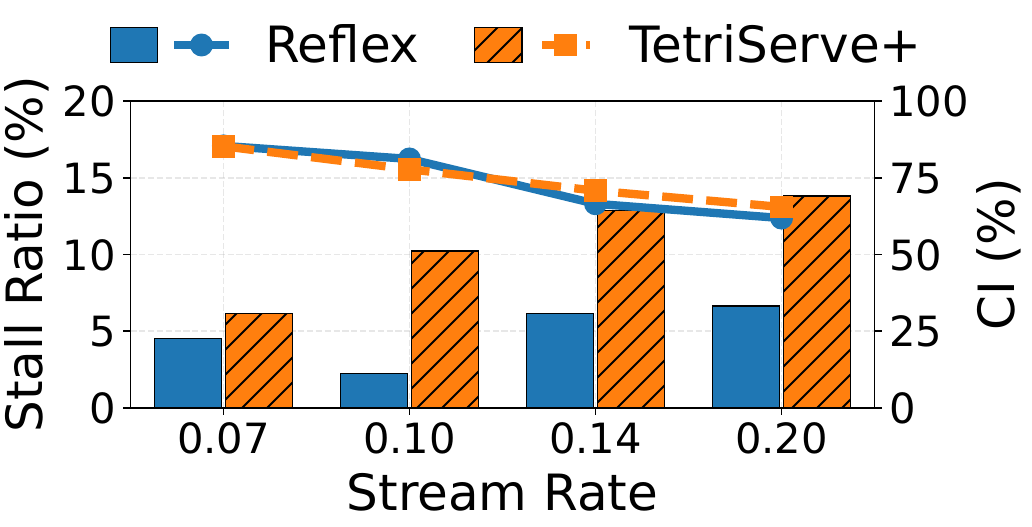}
  \vspace{-12pt}
  \caption{\textbf{Left:} Effectiveness of the parallelism controller.
  \textbf{Right:} Effectiveness of the stage scheduler.}
  \label{fig:stage-scheduler-ablation}
  \vspace{-12pt}
\end{figure}

\PHB{Effectiveness of the Parallelism Controller.}
\label{sec:parallelism-controller-microbenchmark}
We compare \sysname{}'s decoupled scaling
(\S\ref{sec:parallelism-controller}) with Sync KV Transfer for
LingBot-World 2.0 at 480p on eight H800 GPUs.
Both methods expand from four to eight GPUs for one to five denoising steps
before returning to four GPUs. Figure~\ref{fig:stage-scheduler-ablation}
(left) reports the average latency per accelerated step, including scale-up
and scale-down overheads (100\,ms in total for Sync KV Transfer).
\sysname{} achieves lower latency across all five window lengths, reducing
the one-step latency by 41.7\% (105\,ms versus 180\,ms) and the five-step
average by 10.4\% (89.6\,ms versus 100\,ms).

\PHB{Effectiveness of the Stage Scheduler.}
We next isolate the effectiveness of \sysname{}'s stage scheduler
(\S\ref{sec:slack-aware-staged-scheduler}) by comparing it
against \tetriserve{} on 16 NVIDIA H800 GPUs using four concurrent streams with
a mix of 368p and 480p resolutions. To decouple stage scheduling from
action-triggered rollback, we fix the user control to \texttt{W} throughout each
stream and vary the stream arrival rate from 0.07 to 0.20~streams/s. As shown in
Figure~\ref{fig:stage-scheduler-ablation} (right), both schedulers achieve
comparable on-time chunk delivery rates (CI within 4.3 percentage points across
the sweep), but \sysname{} consistently achieves a much lower playback stall
ratio. This gap highlights a key limitation of binary deadline-attainment
metrics such as CI: counting the fraction of chunks delivered on time does not
capture how long the client stalls when a deadline is missed. By explicitly
accounting for client buffer slack and minimizing cumulative stall duration when
lending GPUs across stage boundaries, \sysname{} reduces the stall ratio by
26.7--78.3\% across the tested arrival rates (for instance, cutting the stall
ratio from 10.2\% to 2.2\% at 0.10~streams/s).

\begin{figure}[t]
  \centering
  \includegraphics[width=0.49\columnwidth]{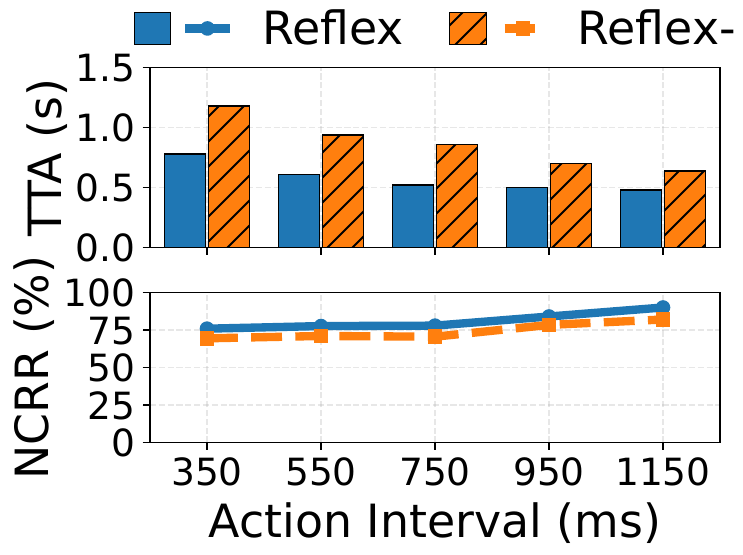}
   \includegraphics[width=0.49\columnwidth]{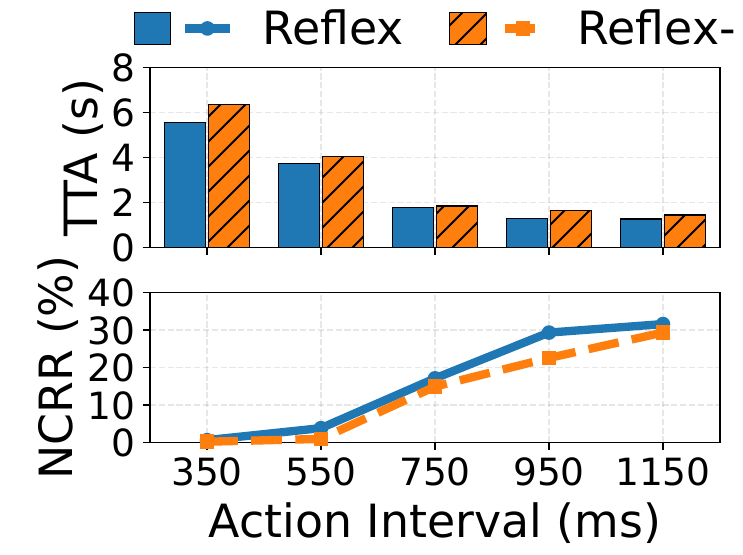}
  \caption{\textbf{Left:} Effectiveness of the action response scheduler
  with same-resolution sessions.
  \textbf{Right:} Effectiveness with mixed-resolution sessions.}
  \label{fig:action-scheduler-ablation}
\end{figure}
\PHB{Effectiveness of the Action Response Scheduler.}
Finally, we isolate the benefit of \sysname{}'s action response scheduling
(\S\ref{sec:action-changes}). We compare \sysname{} against
\sysname{}$^{-}$, a variant that disables action response scheduling and applies
each incoming action to the first chunk whose generation has not yet started.
We evaluate two
multi-session settings across varying action intervals: a homogeneous setting
with two 368p sessions on eight NVIDIA H800 GPUs, and a heterogeneous setting
with one 368p session and one 480p session on 16 H800 GPUs.

As shown in Figure~\ref{fig:action-scheduler-ablation}, as the action interval
increases, both methods achieve lower TTA and higher NCRR due to reduced
regeneration contention. Across all tested intervals in both the
same-resolution (left) and mixed-resolution (right) settings, \sysname{}
consistently outperforms \sysname{}$^{-}$ because aborting superseded in-flight
stages, restoring KV state in place, and borrowing peer GPUs allow the
regenerated chunk to finish before the currently playing chunk ends. Across the
sweep, \sysname{} increases NCRR over \sysname{}$^{-}$ by 5.6--8.0 percentage
points in the same-resolution setting and by 0.4--6.8 percentage points in the
mixed-resolution setting (for example, raising NCRR from 22.5\% to 29.3\% at a
950\,ms action interval in the mixed-resolution setting), while consistently
reducing TTA in both configurations.

\section{Related Work}
\label{sec:related-work}

\subsection{Video Generation and Serving}

Diffusers, xDiT, VideoSys, and FastVideo provide model pipelines and parallel
execution support~\cite{diffusers2022,xdit2024,videosys2024,fastvideo2025}.
TetriServe packs heterogeneous image requests and adjusts sequence parallelism
at denoising-step boundaries; GF-DiT also schedules DiT
parallelism~\cite{tetriserve2025,gfdit2026}. DiffServe uses query-aware model
scaling, and FlashDiff schedules regional diffusion
work~\cite{diffserve2024,flashdiff2026}. \sysname uses fixed generation-quality
settings and plans dependent chunks whose timing depends on playback
and live control updates.

TurboServe addresses long-lived streaming video through session placement,
batching, migration, and GPU scaling~\cite{turboserve2026}. SlackServe adapts
streaming resource allocation via lossy quality control that can degrade video
quality~\cite{slackserve2026}. \sysname preserves full generation quality and
focuses on action-triggered decisions: which buffered content remains valid,
which continuation to regenerate, and how to allocate compute before its
deadline.

\subsection{Worker Startup and Stateful Serving}

Nexus, Clockwork, and AlpaServe schedule DNN inference under strict latency
targets, exploit predictable execution, and share model-parallel resources across
bursty requests~\cite{nexus2019,clockwork2020,alpaserve2023}. \sysname combines
execution profiles with worker readiness, using parallel peer-GPU RDMA
weight loading and completion-time routing to meet startup, playback, and
action deadlines.

Orca schedules at iteration boundaries, vLLM manages paged KV state,
and Sarathi-Serve combines chunked prefill with
decoding~\cite{orca2022,vllm2023,sarathiserve2024}. DistServe separates
execution phases, Llumnix migrates live requests and KV state, and Mooncake
disaggregates KV storage and
transfer~\cite{distserve2024,llumnix2024,mooncake2025}. WorldMove studies
exact-state migration and schedulability conditions for moving live
world-model sessions~\cite{worldmove2026}.
\sysname decouples attention from KV-independent parallelism when borrowing
helper GPUs: it immediately expands KV-independent computation while
asynchronously preparing expanded KV state in the background and writing back
only incremental KV updates upon scale-down.

\subsection{Interactive Response and Measurement}

Cloud gaming measures the path from user input to displayed
feedback~\cite{looptailor2025}. Outatime predicts inputs and speculatively
renders frames, validating and correcting them before
display~\cite{outatime2015}. \sysname also measures displayed feedback, using
buffered video as scheduling slack and regenerating a valid continuation
when controls change.

WorldMark formalizes motion response latency after an
action switch through generated-video dynamics~\cite{worldmark2026}.
ActionSplice measures action-to-decoded-output latency and stale frames
around a control change~\cite{actionsplice2026}. The realtime SGLang video
client uses adaptive buffering and can discard queued frames from earlier
controls when switching to a new response~\cite{sglangRealtimeSource2026}.
\sysname links startup and playback metrics to per-action display times,
mapping queued inputs to FIFO action slots so every submitted action is
displayed and accounted for in TTA and NCRR.

\section{Conclusion}
\label{sec:conclusion}

We presented \sysname, a real-time serving system for interactive world models
that combines parallel peer-GPU RDMA weight provisioning and startup-aware
routing, decoupled $(A,S)$ sequence parallelism with stage scheduling, and
stage-boundary preemption with in-place KV rollback.
Across realistic streaming and interaction traces on a 32-GPU H800 cluster,
\sysname reduces TTFC by up to 44.0\%, stall ratio by up to 66.3\%, and TTA by
up to 65.3\%, while improving CI by up to 30.5\% over state-of-the-art
baselines.

\bibliographystyle{mlsys2025}
\bibliography{reference}

\end{document}